\documentclass[twocolumn,apj]{openjournal}
\usepackage{url}
\usepackage{hyperref}
\usepackage{xcolor} 
\usepackage{listings}
\shorttitle{MSC completeness}

\begin{document}

% for float placement:
\renewcommand{\topfraction}{1.0}
\renewcommand{\bottomfraction}{1.0}
\renewcommand{\textfraction}{0.0}

\newcommand{\kms}{km~s$^{-1}$\,}
\newcommand{\masyr}{mas~yr$^{-1}$\,}
\newcommand{\msun}{$M_\odot$\,}
% Standard OJA format: prints the keyword name and suppresses the UAT ID
\newcommand{\uat}[2]{#1}

\title{Hierarchical stellar systems: the MSC catalogue and its completeness.}

\author{Thibault Merle}
\affiliation{BLU-ULB, Institut d’Astronomie et d’Astrophysique, Universit\'e Libre de Bruxelles, 1050 Brussels, Belgium}
\affiliation{Royal Observatory of Belgium, Avenue Circulaire 3, 1180 Brussels, Belgium}
\email{tmerle@ulb.ac.be}

%\author[orcid=0000-0002-2084-0782]{Andrei Tokovinin}
\author{Andrei Tokovinin}
\affiliation{Cerro Tololo Inter-American Observatory, NSF's NOIRLab
Casilla 603, La Serena, Chile}
\email{andrei.tokovinin@gmail.com}

\begin{abstract}
The Multiple Star Catalogue (MSC) reflects the current census of stellar hierarchical systems with 3 to 8 components. We present its 2026 update, comprising 6080 reliable hierarchies, review its input sources, selection restrictions, and methods for estimating periods and masses, and introduce a new web portal, MSC Navigator (\url{https://astro.ulb.ac.be/msc/}), providing interactive visualization and IVOA TAP/ADQL query access. We quantify the MSC completeness from cumulative distance distributions anchored in the immediate Solar Neighbourhood: within $20$~pc, the catalogue is $(44\pm8)\%$ complete overall and $(75\pm14)\%$ complete for solar-type primaries ($0.8 \le M_1/M_\odot \le 1.5$), with completeness at $100$~pc dropping steeply with decreasing mass from $(26\pm8)\%$ for FGK dwarfs to $(3\pm1)\%$ for M dwarfs. Beyond system-level incompleteness, the decline of the high-order fraction $f_{\ge 4}$ between $25$ and $100$~pc reveals substantial hierarchical-level incompleteness like quadruples misclassified as triples. Extrapolation to $25$~pc implies a solar-type hierarchical fraction as high as $(21 \pm 9)\%$, suggesting that roughly half of non-single solar-type stars belong to triples or higher-order systems. Period distributions exhibit strong observational selection: wide ($>10^3$~au) hierarchies dominate within $100$~pc, an emerging sequence with moderate period ratios ($P_{\mathrm{out}}/P_{\mathrm{in}} \sim 10$) hints at joint inward migration, and compact hierarchies ($P_{\mathrm{out}} < 10^3$~d) are intrinsically rare. Comparing eccentricity--period diagrams across mutually exclusive MSC, SBX, and quality-filtered Gaia DR3 samples confirms an intrinsic intermediate-period ($10 \le P \le 10^3$~d) low-eccentricity void, likely imprinted by circumbinary-disk interactions and reinforced by outer-companion dynamics in hierarchies.
\end{abstract}


%\keywords{\uat{Galaxies}{573} --- \uat{Cosmology}{343}

%% https://astrothesaurus.org

%\maketitle

%---------------------------------------------------------
\section{Introduction}
\label{sec:intro}

Stars form in groups which dissolve in the Galaxy relatively quickly. Many stars, however, remain in gravitationally bound systems of two or more bodies till the end of their life. The triple and higher-order multiple systems have hierarchical structure to remain dynamically stable and are often called {\em hierarchies.} They are studied for various reasons: as relics of star formation bearing traces of the formation mechanisms and early evolution, as a constituent of stellar population, and as progenitors of astrophysically important phenomena \citep{Toonen2020}. The closest solar neighbour, $\alpha$~Cen, is a triple system, suggesting that hierarchies are not rare. Their fraction among  solar-type stars in the field is about 13\%; it increases steeply with increasing mass \citep[see Fig.~1 in][]{Offner2023}.

Information on known hierarchical systems is collected in the Multiple Star Catalogue, MSC. This compilation, started by \citet{MSC1}, has been complemented by \citet{MSC} and is being updated regularly online. Here we present the new incremental update of the MSC in 2026 and the new online service implemented to access and explore this data collection. Its content and the underlying strategy are reviewed. Statistics of the updated catalogue demonstrate clear imprints of the observational selection and quantify the substantial incompleteness of our current multiplicity census even in the immediate Solar Neighbourhood. The main purpose of the MSC is to document the knowledge of multiplicity and to help in  planning new observations. The MSC can be used to study statistical aspects of hierarchical multiplicity if the observational selection is accounted for adequately. The MSC also contains remarkable hierarchies worth of individual study, such as Castor \citep{Torres2022}.

The  Gaia  mission  \citep{Gaia1, Arenou2022, Vallenari2023}  provides, for the whole sky,  precise  astrometry together with other information,  including multiplicity. Dealing with multiplicity   in   Gaia  is   necessary because  it  affects the astrometry. Wide and nearby hierarchies  are resolved by Gaia directly as  three  or  more  distinct sources with common distance and proper motion  \citep{Gaiatriples,Shariat2025b}.  The  majority  of multiples,   however,  are   unresolved.  Various   multiplicity indicators in Gaia (an  elevated reduced  unit weight error,  RUWE, multi-peak transits,  or  variable radial  velocity)  do  not  inform us  on  the parameters of  these subsystems.  Only for  a small  subset of  them Gaia determined  astrometric or  spectroscopic orbits.  The combination  of angular  (0.1~arcsec) and  spectral  ($R \sim  10\,000$) resolution,  the 10.5-yr  time span,   and the  automated pipeline  that   considers  only  binaries  make   Gaia  unsuitable  for a universal characterisation   of  stellar   hierarchies,  apart from  rare  exceptions \citep{Czavalinga2023}. As a consequence, Gaia is powerful and helpless at the same time in the area of stellar multiplicity.

The content of the MSC, its input sources and self-imposed restrictions are briefly introduced in Section~\ref{sec:content}. Section~\ref{sec:update} presents the incremental update and the new MSC web server. Some statistics derived from the MSC and estimates of its completeness are the subject of Section~\ref{sec:stat}. Section~\ref{sec:elogp} deals with the eccentricity--period diagram for low-mass hierarchies. The summary and outlook in Section~\ref{sec:summary} close the paper.

%---------------------------------------------------------
\section{MSC Content}
\label{sec:content}

For completeness, the content of the MSC is reviewed here briefly; the full description is  available in \citet{MSC} and on the web site. Our approach to the object selection and parameter estimation is commented below. 

%---------------------------------------------------------
\subsection{Structure of the Catalogue}
\label{sec:stru}

The MSC consists of four tables linked by a common 10-character key. These MSC codes are based on the rounded J2000 positions  and, for most resolved pairs, coincide with such codes in the Washington Double Star Catalog, WDS \citep{WDS}. The {\em components} table (COMP) contains standard information on individual sources: positions (J2000), astrometry, photometry, and  identifiers. A hierarchy can contain several distinct sources and, correspondingly, several entries in the components table. One (usually the brightest) star is declared as the primary component (the MSC code is based on its position), the remaining entries are secondary components. They have the same MSC codes and are distinguished from the primary by  a non-zero angular separation.

A tight unresolved system of three stars has only one entry in the components table, while a wide resolved triple has three separate entries. The distinction between ``resolved'' and ``unresolved'' is pragmatic, depending on the available information. For example, a 1~arcsec ~visual binary AB is featured as one source in most ground-based catalogues, and its attributes (position, magnitudes, etc.) refer to the blend of two stars. When Gaia DR3 measures individual positions and magnitudes of A and B, the MSC can have two separate entries in the components table. However, the near-IR photometry in 2MASS \citep{2MASS} still refers to the blend, and MSC assigns these IR magnitudes to star A. In the MSC, the components table is  a placeholder for the source information, without any deeper implications.  

\begin{figure}
\includegraphics[width=\linewidth]{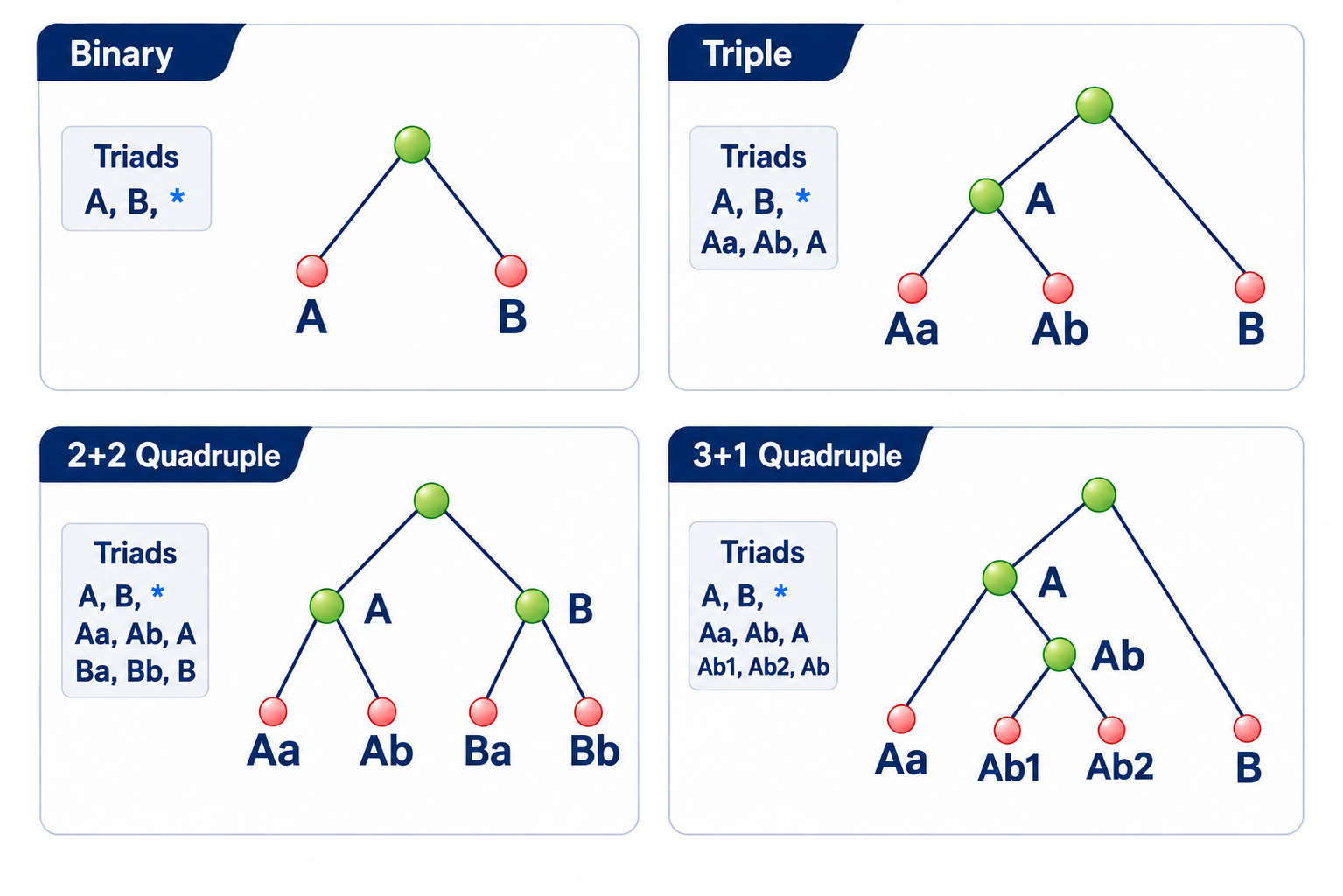}
\caption{Hierarchy of binary, triple, and quadruple systems expressed by graphs (mobile diagrams) and by the (primary, secondary, parent) triads as they appear in the systems table. Green circles represent composite components, pink circles are simple stars.  Quadruple systems can have two (2+2) or three (3+1) levels of hierarchy. Hierarchies are typically identified by discovering additional subsystems, converting a binary into a triple, a triple into a quadruple, etc.
\label{fig:mobile}
}
\end{figure}

Any hierarchical multiple system can be represented as a nested combination of elementary binaries.  The {\em systems} table (SYS) contains information on those binaries: their periods, separations, and parameters of the components. The hierarchical structure is coded as a parent-child relation. Suppose that a triple  system consists of the wide pair of components A and B. This is the topmost level of the hierarchy (root), and its parent is denoted by an asterisk. The inner subsystem in the component A is composed of stars Aa and Ab, and its parent is A. This method of coding hierarchy by  triads (primary, secondary, parent) is both rigorous and flexible (Figure~\ref{fig:mobile}). In the above example, the component A of the outer pair is not a single star, but a conglomerate of two stars Aa and Ab. If, in the future, a close companion to Ab is found, it  becomes a conglomerate of Ab1 and Ab2, and the component A would contain three stars instead of two. In this example, the designations like A, Aa, Ab1, etc. appear hierarchical, as recommended by the IAU \citep{Tok2005}, but this is not formally required in the MSC.\footnote{The triads  (John, Mary, *) and (Paul, Peter, Mary) are acceptable designations for  a triple system, although traditional short designations are preferable.}  Encoding the hierarchy only by names \citep{Hessman2010} requires changing names in response to new discoveries. 

The term ``component'' appears here in two distinct contexts. In the system table, it refers to a node of the hierarchy, linked to other nodes by the parent-child relationship. In the above example, the triple contains components A and B at the upper (outer) level, Aa and Ab at the inner level. Only three of those components (Aa, Ab, and B) are simple stars, as long as new inner subsystems are not discovered (then the triple becomes quadruple, etc.). On the other hand, the components table can have a single entry A or two entries A and B, depending on the available data, which, in turn, are governed by the angular separation and observing techniques. In this sense, MSC differs from  the approach adopted by SIMBAD. They try  to differentiate between individual stars and  blends by  adding  letters like  AB  or B  to  known sources,  and create  new entries,  e.g.   HD~123B and  HD~123A   (the Henry  Draper catalogue contains only HD 123). This resolved pair is in orbital motion, so the positions and  PMs of A and B change  with time, deviating from their SIMBAD  astrometry in a  non-linear way. Component B contains two stars. Fortunately, SIMBAD does not  go too far by creating objects HD~123Ba  and  HD~123Bb.    For technical  reasons, the COMP table in MSC uses   single upper-case letters as their names,  and the HD  and HIP fields contain  only integers (without appended letters). 

The {\em orbit} table (ORB) holds elements of Keplerian orbits for individual subsystems, when available. Each orbit has 10 elements (period $P$, periastron epoch $T$, eccentricity $e$, angular semimajor axis $a$, position angle of the node $\Omega$, longitude of periastron $\omega$, inclination $i$, RV amplitudes $K_1$ and $K_2$, and systemic velocity $V_0$). Thus, visual and spectroscopic orbits are merged in the common table. The missing values (e.g. RV amplitudes in a visual orbit) are replaced by zero. The orbits are related to the subsystems by matching (primary, secondary) literals. Several alternative orbits for a given subsystem may be present. For astrometric orbits, $a$ is the amplitude of the photocenter. The argument of periastron $\omega$ is defined modulo 180\degr for visual-only orbits and refers to the primary component for spectroscopic orbits. The latter situation is reflected by letters A and B in the ORB table.

Finally, the {\em notes} table contains text notes in free format referring to a particular system. A 19-character field is reserved for optional bibcodes of papers related to the content of the note.  To summarize, a multiple system is described by the two main tables, COMP and SYS, with a flexible number of entries in each. As a minimum, a triple must have one (primary) component and two subsystems. The two other tables, ORB and NOTES, are optional and can have an arbitrary number of entries per hierarchy. 

%---------------------------------------------------------
\subsection{Restrictions}
\label{sec:rest}

By the end of the 20th century, only a modest number of hierarchical systems were known (mostly visual binaries hosting inner visual, spectroscopic, or eclipsing subsystems). Now the situation  has changed dramatically owing to all-sky surveys, primarily Gaia. Thousands of wide resolved triples are found in Gaia by \citet{Shariat2025b}. In addition, many wide binaries have inner subsystems detected by Gaia; their periods, however, remain unknown until they are resolved \citep{GKM,Hartman2025}. Although these candidates are excellent targets for further exploration, we do not include in the MSC new candidates with unknown periods or separations because they do not contribute to the multiplicity statistics. For this reason, candidate hierarchies from \citet{Bashi2024} are ignored. Considering that wide (resolved) triples are well-represented in the 100-pc volume, more distant resolved Gaia triples from \citet{Shariat2025b} are also ignored. We add  new hierarchies only within 1\,kpc;  parameters of more distant systems are usually uncertain. This said, distant hierarchies are not removed from the MSC explicitly, and interesting systems are added regardless of the distance.  

Many triple systems detected by eclipse time variation (ETV, or E* type) were later disputed:  periods of close binaries can vary for several reasons apart from tertiary companions. We no longer consider such triples without additional proofs, e.g. astrometric acceleration. In   06436$-$0106, \citet{Hajdu2017} found via ETV two tertiary companions with periods of 272 and 831 days. Such a non-hierarchical system should be dynamically unstable, so it is classified in the MSC as unconfirmed.

% 2017MNRAS.471.1230H  06436-0106

Very wide common proper motion (CPM) pairs are  not necessarily bound: they could be co-moving members of  dissolving clusters. The borderline between wide binaries and young  moving groups is uncertain. The approximate outer period limit of 2-3 Myr is imposed in the MSC, and  wider pairs are considered as uncertain or potentially unbound. Some  wider pairs are present in the systems table, but not linked to the hierarchy. Our approach differs from WDS, where all CPM pairs are considered irrespective of their separation. Subsystems proven to be spurious are also often present in the MSC for reference, but not included in the hierarchy.  

The reality of hierarchical systems is coded by grades attached to their primary components. Reliable multiples have grades 5 or 4. Grade 3 is reserved for hierarchies with yet unknown periods, grade 2 to uncertain hierarchies (e.g.  06436$-$0106 mentioned above or very wide CPM pairs hosting subsystems), and grade 1 means systems that are, to the best of current knowledge, not triple. The grades are revised in response to new information. For example, a well-known triple system of grade 5 (at least one orbital period is determined reliably, rather than estimated) gets grade 3 when it is found that it hosts additional subsystem with yet unknown period. Hierarchies of grades 1 and 2 are kept in the MSC to avoid their ``rediscovery'' in the literature. Some authors prefer to be inclusive and keep unconfirmed or refuted hierarchies in their compilations \citep[e.g.][]{Thebault2025}. 
The MSC contains hierarchical systems composed of stars or brown dwarfs, excluding planets; exohosts belonging to hierarchies are mentioned in the notes.

%2025A&A...700A.106T

%---------------------------------------------------------
\subsection{Masses, Separations, and Periods}
\label{sec:per}

Masses in the MSC are estimated from absolute magnitudes under the assumption that the stars are on the main sequence and obey the standard mass-magnitude relations \citep{Pecaut2013}. For subgiants and giants this assumption still gives reasonable (albeit inaccurate) masses. However, some wide and faint companions, expected to be very red, are not found in 2MASS. Such companions are considered  potential white dwarfs (spectral type WD?) and assigned masses of 0.5 \msun. In some cases the ``blue'' colour of these WD candidates is found by Gaia. Further study is needed to confirm the WD status of these companions using multi-band photometry. 

\begin{figure}
\epsscale{1.1}
\includegraphics[width=\linewidth]{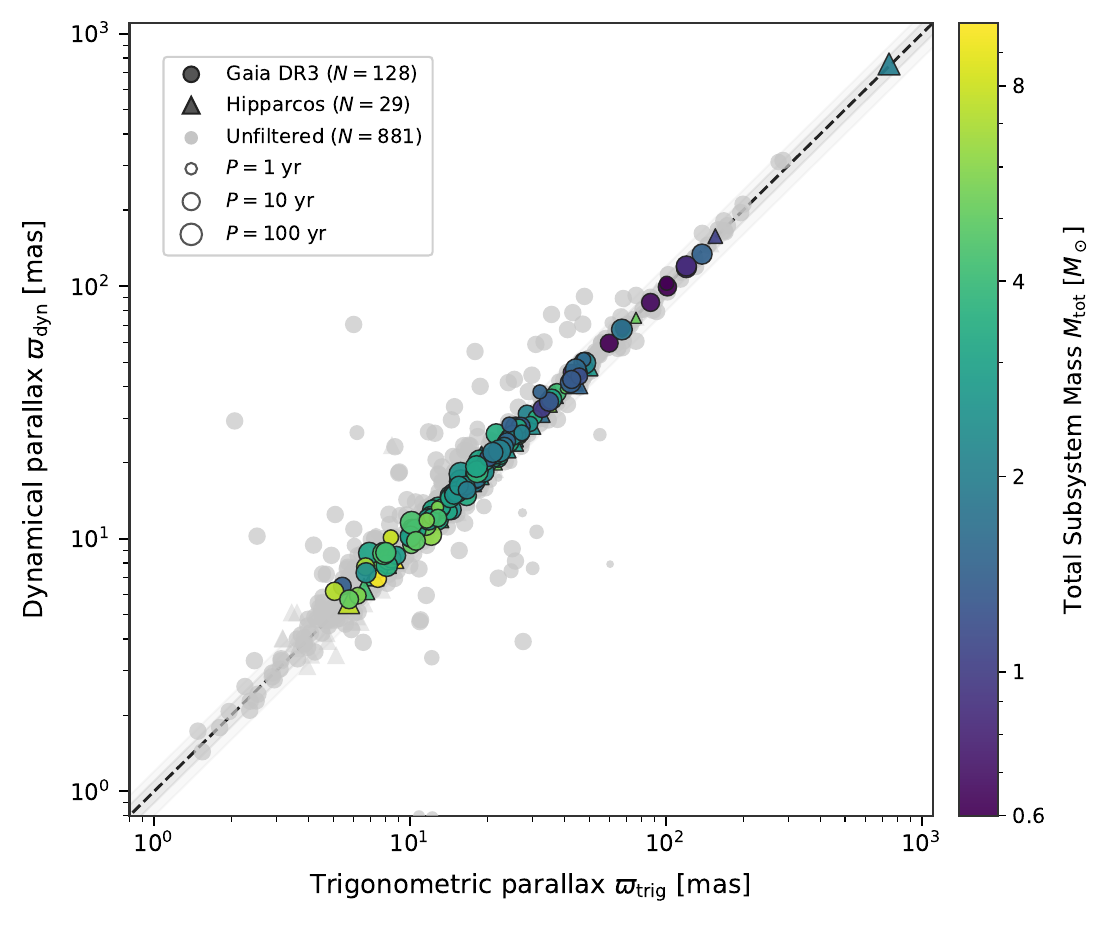}
\caption{Comparison of trigonometric and dynamical parallaxes. The dashed line marks equality. As shown in the legend, the symbols denote sources of trigonometric parallaxes, visual orbit quality, and periods, while their colours code the mass.
\label{fig:plotdist}
}
\end{figure}

Orbits of resolved binaries, together with parallaxes, provide the sum of masses. Alternatively, the sums of estimated masses $M$ and the orbital elements $P$ (yr) and $a$ (arcsec) can be used to determine dynamical parallaxes
\begin{equation}
 \varpi_{\rm dyn} = a\, M^{-1/3} P^{-2/3}
\label{eq:plx}
\end{equation}
with $\varpi_{\rm dyn}$ in arcsec. Figure~\ref{fig:plotdist} compares $\varpi_{\rm dyn}$  derived in this way from visual orbits of acceptable quality (grades 1--2 in ORB6) and periods lower than 300~yr, 
%on one side, grade 5 of MSC on the other side) 
with trigonometric parallaxes  measured   by  Gaia   DR3   (mostly)   or Hipparcos. This  plot  showing no systematic discrepancy between dynamical and trigonometric parallaxes is an  indirect verification of the  MSC masses. The deviations are mostly attributable  to the mediocre quality of some visual orbits (grey dots in Fig.~\ref{fig:plotdist}).

% Ding et al. (2025} explored DR3 parallax zero-point using orbital parallaxes; not really relevant here. 

Periods of resolved subsystems without orbital solutions are estimated from their masses and separations according to the third Kepler law. The separations are converted to linear units using the parallax and assumed to equal the semimajor axis $a$ (simulations show that projected separations differ from $a$ within a factor of two, and their median is close to $a$). These  estimated periods $P^*$ differ from the unknown true periods $P$ within a factor of $\sim$3. Separations of unresolved subsystems are estimated in the same way from their periods, masses, and parallaxes.  

%---------------------------------------------------------
\subsection{Photometry}
\label{sec:ptm}

% AT: I do not notice any features around V-K~2. 

The  MSC is  not  a photometric  catalogue, and  its photometric  information is  often inaccurate  or  inconsistent.  For example, the $V$ magnitude of a component in the COMP table may differ from its magnitude  in the SYS table because they  come from different sources.  Whenever  possible, we  tried  to  split the  magnitudes in SYS between  primary  and secondary  stars  using  the flux  ratios  (if the subsystem is resolved   spatially  or   spectrally)  or   guided  by   the  eclipse amplitudes. Flux ratios in the literature do not always  refer to the $V$  band, but  this circumstance  is silently  ignored.  The  main purpose  of assigning individual  magnitudes in SYS is to  estimate the masses,  at least crudely. Magnitudes and  masses determined in the  original papers, when available,  are preferred (mass code 'r' in SYS).

The COMP table lists magnitudes in six photometric bands. In this upgrade, we replaced the $I$-band magnitudes (which were mostly unavailable) by the Gaia $G$ magnitudes, so the  bands are now $B$, $V$, $G$, $J$, $H$, $K$. The $JHK$ magnitudes come almost exclusively from 2MASS \citep{2MASS}. The angular resolution of 2MASS, about 2~arcsec, means that magnitudes of closer pairs refer to their combined light (blend); they are attributed to the primary component, e.g. A. If the secondary component B is also present in the COMP table, it  has only the $V$ and $G$ magnitudes.  The $V-K$ colour of A is biased (reddened) because its $V$ magnitude does not  contain the contribution from B, but its $K$ magnitude does. Even in $\sim$5~arcsec ~pairs, where 2MASS lists $JHK$ magnitudes for both stars, the flux of B is often overestimated (the blend is not fully resolved photometrically), and such secondary stars are located in the $(M_V, V-K)$ colour-magnitude diagram (CMD) well above the main sequence. We noted and removed such biased $JHK$ magnitudes of many secondary components. The Gaia magnitudes $G_{\rm BP}$ and $G_{\rm RP}$, not used in the MSC, are similarly biased by blending.  

\begin{figure}
\centering
\includegraphics[width=0.92\linewidth]{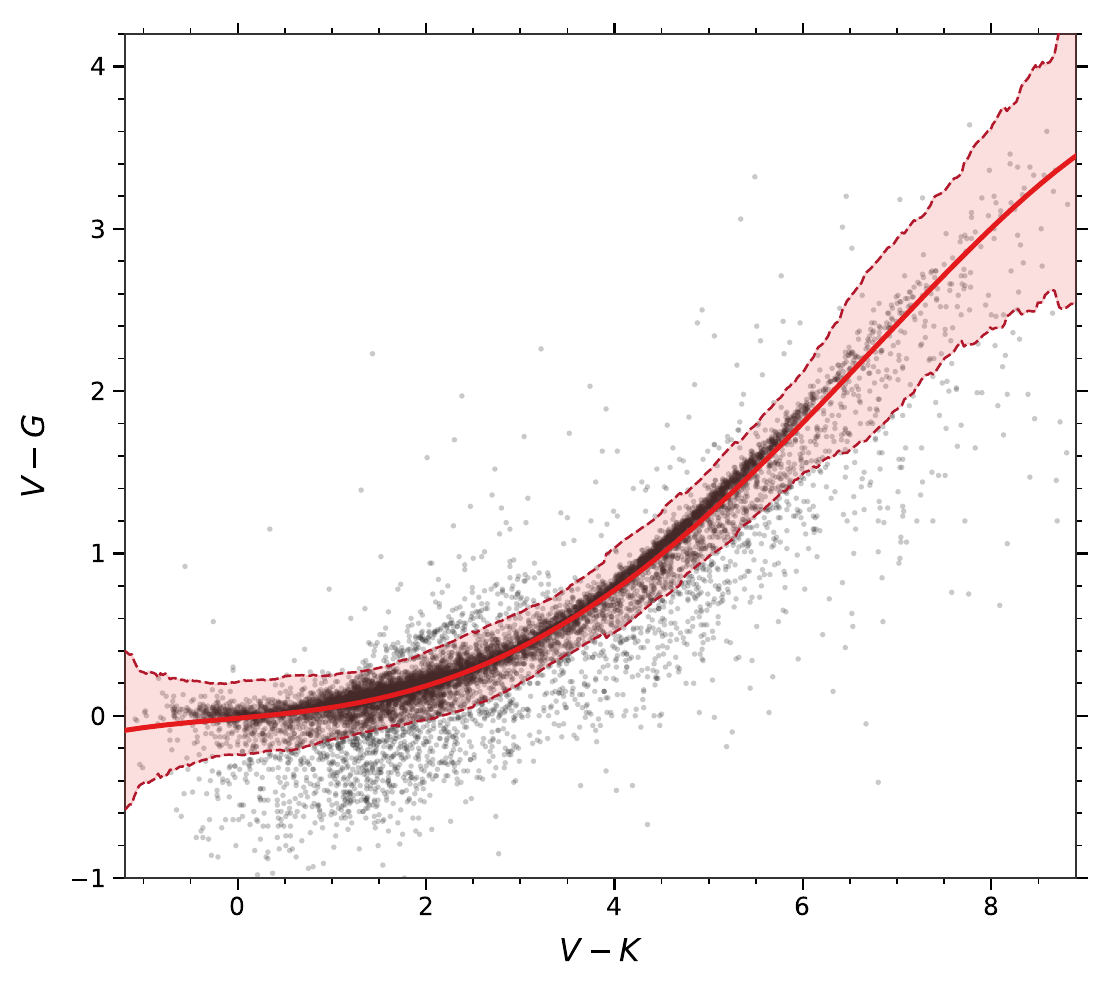}
\caption{Colour-colour diagram based on photometry in the COMP table. The red line and shaded area are a 4th order polynomial and a running dispersion. 
\label{fig:VGVK}
}
\end{figure}

To illustrate photometry in the COMP table, Figure~\ref{fig:VGVK} plots the $(V-G, V-K)$  colour-colour diagram for 10974 cases where all three magnitudes are present. The $V-G$ colour, independent of 2MASS, is reasonably well correlated with the $V-K$ colour. However, the scatter is large for the reasons outlined above (with a running standard deviation of about 0.27 mag).
Cooler late-K and M dwarfs ($V - K > 5$) show increasing dispersion (rising from 0.25 to $\sim0.60$ mag) arising from molecular band sensitivity (TiO, VO, water vapor), metallicity sensitivity, and intrinsic stellar variability.
Strong outliers were examined, some were corrected, but many still remain.

\begin{figure*}
    \centering
    \includegraphics[width=\linewidth]{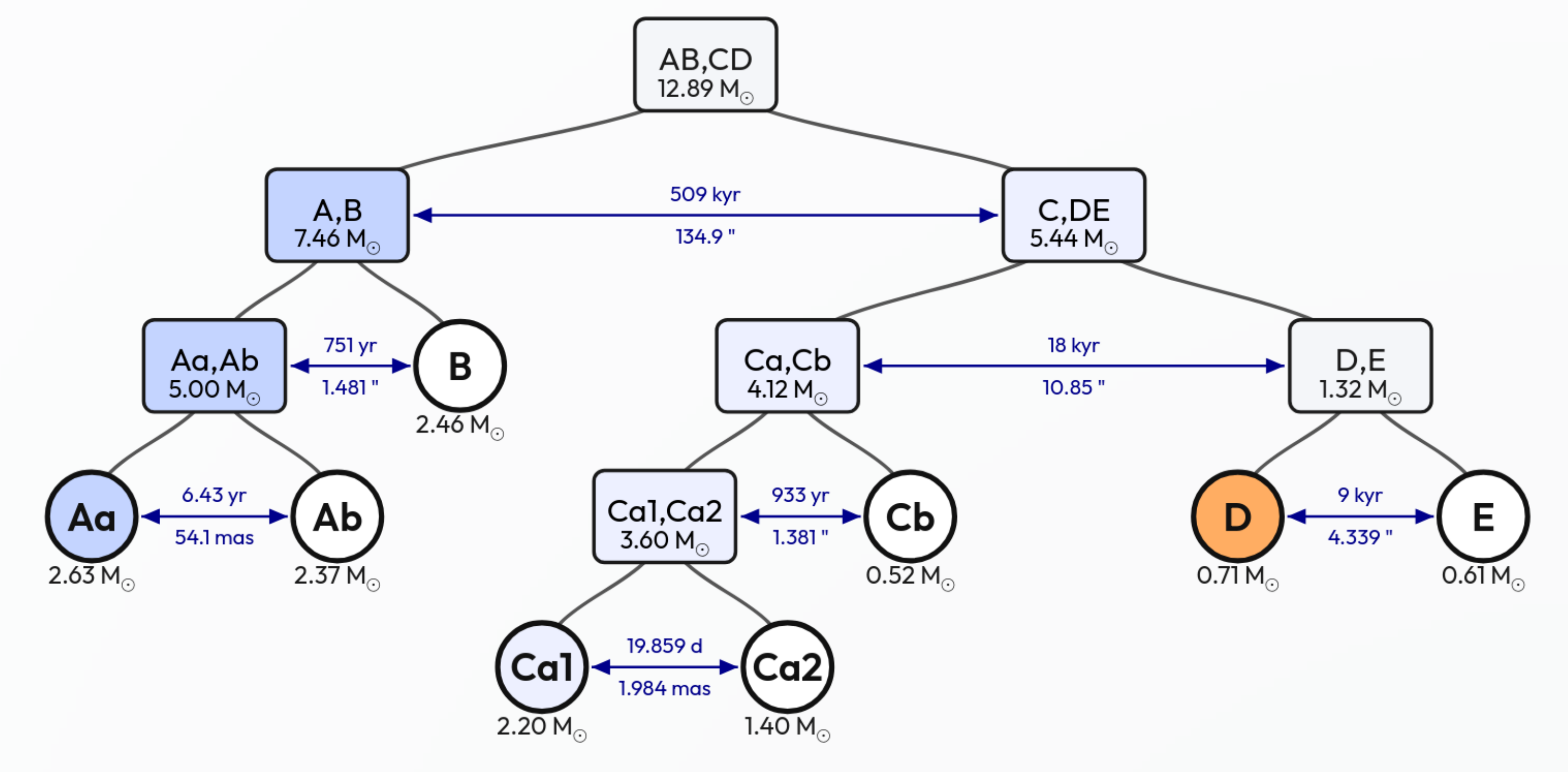}
    \caption{Mobile diagram of the highest multiple system $\varepsilon$~Cha  (3+5 configuration) with 8 components and 4 hierarchical levels in MSC. Colours code the spectral type. No colour means unknown spectral type.}
    \label{fig:epsCha}
\end{figure*}

%---------------------------------------------------------
\section{Incremental Update and  New Web Server}
\label{sec:update}

% sources. bibcodes, navigator

%---------------------------------------------------------
\subsection{Input Sources and Bibcodes}
\label{sec:source}

The MSC is updated by scanning major astronomical journals: AJ, MNRAS, and A\&A,  and identifying papers  on stellar hierarchies.  The latest scanned issues are  of June 2026.  Other journals (e.g.   ApJ) are not scanned systematically, and papers published there are considered only when  they  get our  attention.  About 514 papers, mostly published after 2010, were scanned, 90 of those are from 2024--2026.  Almost certainly,  the  MSC  misses  some published information. On the other hand,  unpublished data contributed by the authors (e.g. recent discoveries and orbits) are included.

From the outset, the MSC did not keep track of references on each multiple system, hoping that they can be found in SIMBAD or ADS. References in free format were provided occasionally in the notes. This differs from the SB9, where references in the form of bibcodes  are part of the data collection \citep{SB9,SBX}, and from the ORB6 and WDS, where each paper is assigned an internal code that accompanies the orbits and the measurements. Later, notes in the MSC were supplemented  by the optional bibcodes, which were also progressively included in the comment fields of the  SYS and ORB tables.  In this update, an effort has been made to replace free-format citations by the regular bibcodes in the comments to both tables. Exception is made for some data sources, e.g. Gaia or speckle interferometry.  The updated NOTES table contains 797 unique bibcodes.

%---------------------------------------------------------
\subsection{MSC Navigator}
\label{sec:mscx}

The updated tables of the MSC are posted on its site at CTIO as tar-ball files; it is also accessible via an old (2005) web interface.\footnote{
\url{https://www.ctio.noirlab.edu/\~{}atokovin/stars/} } 
The previous (2023) update is  available as Vizier  catalogue {\tt J/ApJS/235/6}.\footnote{
\url{http://vizier.u-strasbg.fr/viz-bin/VizieR-4?-source=J/ApJS/235/6}}

Recently, the SB9 catalogue of spectroscopic orbits has been migrated to the new server SBX based on the underlying SQL relational database \citep{SBX}. The new interface to SB9 allows extended search by SIMBAD identifiers and Gaia coordinates. It also provides new ways to query SB9 using ADQL through the Table Access Protocol (TAP) as defined by IVOA standards. This modern approach is now extended to the MSC: the catalogue is hosted by the same server as SBX and is accessible via modern web interface called {\em MSC Navigator.}\footnote{ \url{https://astro.ulb.ac.be/msc/}} It implements the same philosophy as the new SBX, allowing versatile search by identifiers or position, TAP queries, and bulk downloads. 

The database model is made of four tables, following the structure described in Sect.~\ref{sec:stru}: (i) COMP table which stores resolved components, astrometry and photometry, (ii) SYS table storing subsystems identified by triads (child1, child2, parent): their separation on the sky, as well as the spectral types and estimated periods and masses of children, (iii) ORB table storing detailed orbital elements where they exist, and (iv) NOTES  table with remarks on the system. The primary key for the relational tables is the WDS-like identifier which allows joining tables in the TAP queries.  

In the home page of MSC Navigator, famous examples of typical well-known and well-characterized systems are presented: the famous Algol triple system ($\beta$~Per) where the distant star is on an outer orbit at right angle with the inner post-mass transfer eclipsing binary; the quadruple system Capella ($\alpha$~Aur) formed of two orbiting pairs; the sextuple system Castor ($\alpha$ Gem) made of three spectroscopic binaries, etc. Multiplicity statistics are also presented from 4900 triples to one octuple ($\varepsilon$~Cha, see Fig.~\ref{fig:epsCha}), through binaries (refuted hierarchies), and 30 non-hierarchical systems.

For a given system, information on each hierarchy contained in all tables is presented on a single page, where the meaning of each parameter is explained. The mobile diagrams illustrating the hierarchy are generated online with the possibility to show a skymap powered by Aladin Lite. The button {\tt Explore} in the {\tt Components} box retrieves information on individual subsystems from Gaia and other catalogues available in Vizier. The bibcodes are hyperlinked, providing direct access to the corresponding papers in ADS. 

\begin{figure*}[ht]
\epsscale{1.1}
\includegraphics[width=\linewidth]{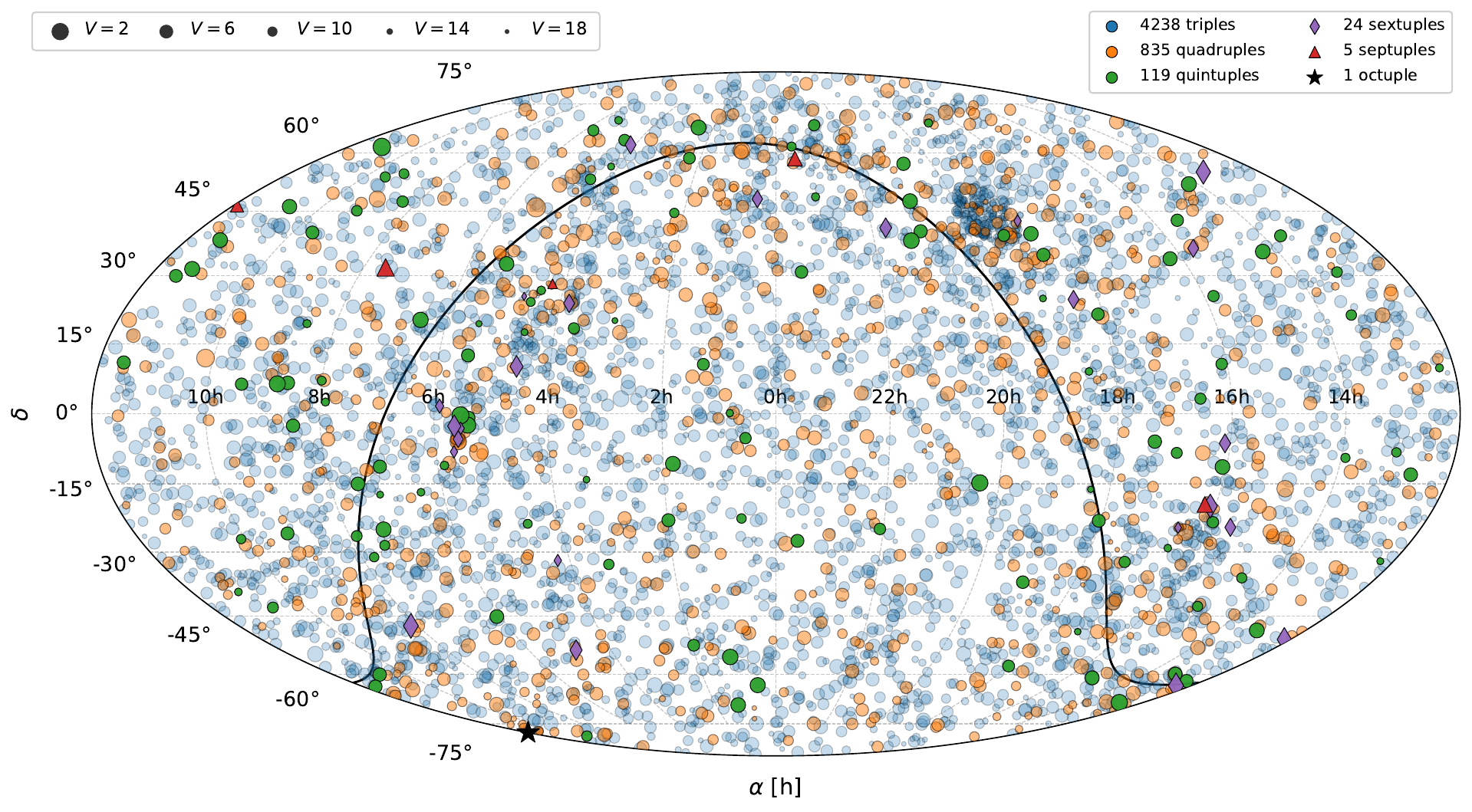}
\caption{Distribution of hierarchies on the sky. The solid line is Galactic equator.
\label{fig:sky}
}
\end{figure*}

As an illustration, we show the octuple system $\varepsilon$~Cha in Fig.~\ref{fig:epsCha}; this is a nearby young moving group including a B-type star and a Herbig Ae star, located at 100 pc with an age of about 5 Myr \citep{Dickson2021}. While Gaia~DR3 demonstrates that HD~104174 (B9) and HD~104237 (Herbig Ae) share essentially identical parallaxes ($9.02\pm0.36$ and $9.38\pm0.04$~mas) and proper motions within their respective sub-orbital wobble uncertainties, their projected separation (15~kau) approaches the tidal radius of dense young groups. As noted by \citet{Trip2023}, while catalogued as a wide hierarchical entity in the MSC, this configuration may simply represent two distinct multiple systems born in the same core that are currently dissolving into the surrounding association. Their kinematics, which link them to the Scorpius–Centaurus complex, further suggest a shared origin within the same parent giant molecular cloud \citep{feigelson2003}.

\begin{deluxetable*}{lcccccc}
\tabletypesize{\scriptsize}
\setlength{\tabcolsep}{2pt}
\tablewidth{\columnwidth}
\tablecaption{Results of the MSC TAP example query.\label{tab:wds_sample}}
\tablewidth{0pt}
\tablehead{
  \colhead{WDS} & 
  \colhead{Parent} & 
  \colhead{Child 1} & 
  \colhead{$V_1$} & 
  \colhead{Child 2} & 
  \colhead{$V_2$} & 
  \colhead{Separation} \\
  \colhead{} & 
  \colhead{} & 
  \colhead{} & 
  \colhead{[mag]} & 
  \colhead{} & 
  \colhead{[mag]} & 
  \colhead{[arcsec]}
}
\startdata
20462$+$3358 & A      & Aa &  2.46 & Ab &  0.00 & 0.945 \\
21148$+$3803 & AB     & A  &  3.79 & B  &  6.68 & 0.913 \\
16309$+$0159 & AB     & A  &  4.17 & B  &  5.21 & 0.898 \\
16054$-$1948 & AB     & A  &  2.67 & B  &  5.98 & 0.851 \\
14038$-$6022 & \nodata & A  &  0.66 & B  &  4.03 & 0.826 \\
00393$+$3052 & A      & Aa &  3.27 & Ab &  0.00 & 0.803 \\
15351$-$4110 & \nodata & A  &  3.50 & B  &  3.60 & 0.797 \\
21405$+$5636 & AB     & A  & 12.80 & B  &  0.00 & 0.711 \\
04382$-$1418 & AB     & A  &  4.02 & B  &  6.95 & 0.702 \\
08592$+$4803 & BC     & B  & 10.80 & C  & 11.00 & 0.700 \\
20210$-$1447 & B      & Ba &  6.17 & Bb &  9.15 & 0.689 \\
15227$-$4441 & \nodata & A  &  3.62 & B  &  5.04 & 0.685 \\
11037$+$6145 & AB     & A  &  1.87 & B  &  4.81 & 0.590 \\
18501$+$3322 &	A 	  & Aa &  3.60 &	Ab  & 	8.20	& 0.500\\
\enddata
\tablecomments{$...$ means that this system is at the root of the hierarchy, i.e. there is no parent. $V_2 = 0.00$ denotes an unknown magnitude.}
\end{deluxetable*}

Apart from exploring the MSC data through the web interface, there are two ways to download the MSC catalogue: (i) simply by downloading the full tar archive from the home page; (ii) by extracting targeted data through TAP queries of the database. In the last case, examples are provided and are based on SQL queries of the relational database. This is an example SQL query:

%\begin{minted}{sql}
%SELECT wds, parent, child1, vmag1, child2, vmag2, s.sep
%FROM sys as s JOIN comp USING(wds)
%WHERE s.sep BETWEEN 0.5 AND 1 AND sunit = '"' 
%AND vmag < 4 AND gr > 3
%ORDER BY s.sep DESC
%\end{minted}
\begin{lstlisting}
SELECT wds, parent, child1, vmag1, child2, vmag2, s.sep
FROM sys as s JOIN comp USING(wds)
WHERE s.sep BETWEEN 0.5 AND 1 AND sunit = '"'
AND vmag < 4 AND gr > 3
ORDER BY s.sep DESC
\end{lstlisting}
which retrieves 14 subsystems, component visual magnitudes, and separations in arcsec for hierarchies joined across the {\tt sys} and {\tt comp} tables, filtering for arcsecond-measured separations between 0.5 and 1  with a magnitude under 4 and for hierarchies well characterized (grade larger than 3), and sorts the results from widest to closest separation (see Table~\ref{tab:wds_sample}). Such queries are useful for constructing sample sets for observing programs or conducting statistical analyses.

Finally,  the {\tt Visualize} tab allows users to graphically explore the catalogue. It enables interactive exploration of catalogue-wide physical relationships (e.g., inner vs. outer orbital periods, separations, masses, mass ratios, magnitude differences, etc.) through dynamically filtered scatter plots that link directly into individual system hierarchies.

%\textbf{
%[More on educational value and visibility. Give picture of web page!] }

%---------------------------------------------------------
%\subsection{}
%\label{sec:}

%---------------------------------------------------------
%\subsection{}
%\label{sec:}

%---------------------------------------------------------
\section{MSC Statistics}
\label{sec:stat}

%---------------------------------------------------------
\subsection{Sky Map}
\label{sec:sky}

%Figure~\ref{fig:sky} plots  the distribution of 5236  hierarchies with known periods (grades 4 and 5)  on the sky. The dense concentration at $(290,+50)$ is the Kepler field.  A weaker concentration at $(250, -25)$ matches the Upper Scorpius association,  and a ``ridge'' near $(60,+10)$ parallel to the Galactic equator  is probably produced by young hierarchies in Taurus-Auriga. [Check North-south asymmetry].

Figure~\ref{fig:sky} plots the all-sky distribution of $5222$ confirmed hierarchical systems with known periods (grades~4 and 5) in equatorial coordinates using a Mollweide projection. The sample comprises 56\% grade~4 hierarchies  and 44\% grade~5 hierarchies, dominated by triples (81\%), and quadruples (16\%), with $148$ higher-order systems (multiplicity 5 to 7, $\sim3\%$) and one unique octuple (WDS~11596$-$7813, $\varepsilon$~Cha), marked with a black star.

Several prominent stellar overdensities are readily identifiable against the field: (i) Kepler Field: the dense concentration at $\alpha \sim 20$~h ($\sim 290^\circ$), $\delta \sim45^\circ$ contains about $260$ hierarchies, most of them  discovered via Kepler transit timing and radial-velocity follow-up; (ii) Upper Scorpius Association: a weaker overdensity at $\alpha \sim 16.5$~h ($\sim 250^\circ$), $\delta \sim -25^\circ$ traces young multiple systems in the Scorpius--Centaurus OB association; and (iii) Taurus--Auriga Ridge: an elongated clump near $\alpha \sim 5$~h ($\sim 75^\circ$), $\delta \sim +15^\circ$ to $+25^\circ$, running parallel to the Galactic equator (solid black curve), corresponds to pre-main-sequence hierarchies in the Taurus--Auriga star-forming complex.

At first glance, the sample exhibits a slight northern excess, with $2764$ systems (53\%) in the northern celestial hemisphere versus $2458$ (47\%) in the south (a surplus of +306 northern targets). However, this asymmetry is almost entirely produced by the Kepler field footprint. Excluding the Kepler field yields 50\% northern systems and 50\% southern ones, demonstrating that the baseline catalogue of confirmed hierarchies is remarkably balanced and homogeneous across both celestial hemispheres.

%---------------------------------------------------------
\subsection{Completeness}
\label{sec:compl}

\begin{figure}[t]
\epsscale{1.1}
\includegraphics[width=1.03\linewidth]{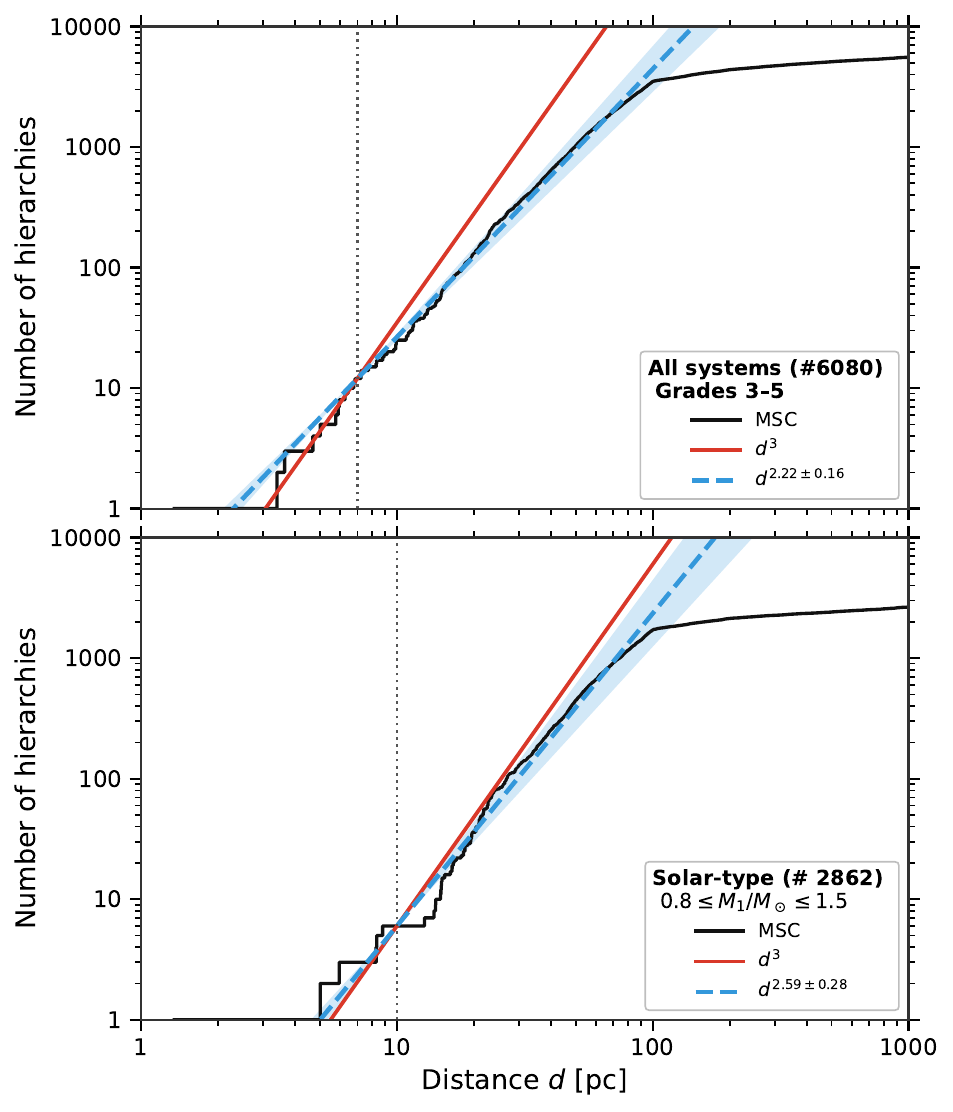}
\caption{Cumulative distribution of distances to MSC hierarchies of grades 3--5 in log--log scale (solid black step curve) for all 6080 systems (top) and for solar-type primaries with individual mass $0.8 \le M_1/M_\odot \le 1.5$ ($N = 2862$, bottom). The solid red line shows the Euclidean $d^3$ relation anchored at the reference distance $d_0$ (vertical dotted line; $7$~pc top, $10$~pc bottom), and the dashed blue line with shaded band shows the anchored power-law fit over $d_0$--$100$~pc and its $1\sigma$ bootstrap slope uncertainty.
\label{fig:dist}}
\end{figure}

Figure~\ref{fig:dist} (top panel) shows the cumulative distance distribution of the 6080 hierarchies of grades 3--5 in the MSC. We model the cumulative count $N(<d)$ within distance $d$ as a power law anchored at a nearby reference distance $d_0$,
\begin{equation}
    N(<d) = N_0 \left(d/d_0\right)^\alpha,
\label{eq:cumdist}
\end{equation}
where $N_0 = N_{\mathrm{obs}}(\le d_0)$ is the observed number of hierarchies within $d_0$, and $\alpha = 3$ corresponds to a homogeneous, complete volume-limited sample. Assuming a nearly complete census within $d_0$, we evaluate completeness at $d > d_0$ in two complementary ways: empirically, as the ratio:
\begin{equation}
C_{\mathrm{obs}}(d) = \frac{N_{\mathrm{obs}}(<d)}{N_0} \left(\frac{d}{d_0}\right)^{-3}    
\end{equation} with nested Poisson uncertainty $C_{\mathrm{obs}}\sqrt{1/N_0 - 1/N_{\mathrm{obs}}}$, considering that the $N_0$ anchor systems are a subset of $N_{\mathrm{obs}}$; and analytically from the fitted power law, as:
\begin{equation}
C_{\mathrm{exp}}(d) = (d/d_0)^{\alpha - 3}
\end{equation}
with uncertainty propagated $C_\mathrm{exp}\ln(d/d_0)\sigma_\alpha$. For each sample, $\alpha$ is fitted by linear least squares in log--log space over $d_0 \le d \le 100$~pc, and $\sigma_\alpha$ is the $1\sigma$ standard deviation from 2000 non-parametric bootstrap resamplings of the hierarchies. For all 6080 systems anchored at $d_0 = 7$~pc ($N_0 = 12$), we obtain $\alpha = 2.2 \pm 0.2$. This shallower-than-Euclidean growth, already noted in previous MSC releases, reflects progressive incompleteness with distance caused by the rapid drop-off of faint low-mass hierarchies and limited angular resolution. The slope flattens abruptly beyond $100$~pc, which is the outer limit of the Gaia Catalogue of Nearby Stars \citep{GCNS}; $57\%$ of MSC hierarchies lie within $100$~pc, while $8\%$ lie beyond $1$~kpc.

Restricting the sample to solar-type primaries with individual primary star mass $0.8 \le M_1/M_\odot \le 1.5$ (Fig.~\ref{fig:dist}, bottom panel), anchored at $d_0 = 10$~pc ($N_0 = 6$), yields a steeper slope of $\alpha = 2.6 \pm 0.3$. Within $20$~pc, the MSC completeness is $75 \pm 14\%$ for solar-type stars, compared with $44\pm 8\%$ for all systems. Because solar-type primaries represent only $27\%$ ($36/131$) of the known hierarchies within $20$~pc, completeness at lower masses must be substantially lower. To quantify this mass dependence directly, we split the MSC grades 3--5 hierarchies with defined primary mass $M_1$ into three disjoint spectral-type regimes: M dwarfs, FGK dwarfs, and OBA stars; together with the low-mass, solar-type, and all-systems samples in Table~\ref{tab:compl}. 
Because massive primaries are rarer locally, the anchor is placed at $d_0 = 7$~pc for M dwarfs, $10$~pc for FGK dwarfs, and $25$~pc for OBA stars. The power-law index increases steeply from $\alpha = 1.8 \pm 0.2$ for M dwarfs to $2.6 \pm 0.2$ for FGK dwarfs, while for OBA stars ($\alpha = 2.3 \pm 0.3$ over
$25$--$100$~pc) the slightly flatter slope reflects the smaller Galactic
thin-disk scale height of young massive stars ($\sim 50-100$~pc)
in addition to observational incompleteness. 
Nevertheless, the empirical completeness rises monotonically with primary mass: $C_{\mathrm{obs}}(100\text{~pc})$ climbs by more than an order of magnitude from $3 \pm 1\%$ for M dwarfs to $26 \pm 8\%$ for FGK dwarfs and $37 \pm 11\%$ for OBA stars. Across the entire low-mass regime ($M_1 < 0.8\,M_\odot$, $N = 1591$), completeness is already only $36 \pm 8\%$ at $20$~pc and falls to $5 \pm 2\%$ at $100$~pc, reflecting the faint apparent magnitudes of M-dwarf hierarchies in spectroscopic, imaging, and Gaia astrometric surveys.

The cumulative $N(<d)$ curves measure system-level completeness, whether a hierarchy is recognized as having at least three stars. They do not capture hierarchical-level completeness: missing an outer companion removes a triple from the MSC altogether, whereas
missing an inner or intermediate subsystem in a quadruple merely downgrades it to a triple. Such a partially detected quadruple still increments $N(<d)$, while depressing the fraction of high-order systems:
\begin{equation}
     f_{\ge 4} = \frac{N_{\ge 4}}{N_{\ge 3}}
\end{equation}
where $N_{\ge 3}$ and $N_{\ge 4}$ are the number of systems with at least three, respectively four, components. This fraction is $f_{\ge 4}=24-25$\% for all systems as well as for systems with solar-type primaries in the full catalogue. In the 25 pc sample, this fraction increases from 11\% for M-type  dwarfs, through 28\% for FGK dwarfs to 67\% for OBA stars. Further than 25~pc the $f_{\ge 4}$ fraction decreases significantly, except for M dwarfs for which it increases to 18\% in 25--50~pc sample before decreasing. 
%Taking $f_{\ge 4}^{\mathrm{true}} \approx 25$\% for solar-type hierarchies (from $<50$~pc), the drop to $20\%$ in $50$--$100$~pc implies that at least $\sim 20$\% of true solar-type $N \ge 4$ hierarchies already catalogued in the MSC between $50$ and $100$~pc are currently misclassified as triples because one of their inner or intermediate subsystems remains unresolved.
We also define the 2+2 architecture fraction:
\begin{equation}
    f_{2+2} = N_{2+2}/(N_{2+2}+N_{3+1}).
\end{equation}
Within $100$~pc, the fraction of $2+2$ quadruples relative to all quadruples ($2+2$ and $3+1$) remains nearly constant at $f_{2+2} \sim 62\%$, reflecting the intrinsic dominance of the $2+2$ architecture over $3+1$ hierarchies. Beyond $300$~pc, however, $f_{2+2}$ jumps sharply to $\sim80\%$ for solar-type stars owing to strong observational selection: TESS, Kepler, and OGLE preferentially detect compact doubly eclipsing ($2+2$) quadruples at large distances, while the MSC stops adding ordinary wide Gaia multiples beyond $100$~pc.

\begin{table*}
\centering
\caption{MSC Grades 3--5 completeness by individual primary mass $M_1$ and spectral type.}
\vspace{4pt}
\footnotesize
\setlength{\tabcolsep}{4.5pt}
\begin{tabular}{l r r r c r@{\,$\pm$\,}l r@{\,$\pm$\,}l r@{\,$\pm$\,}l r@{\,$\pm$\,}l}
\hline\hline
Mass bin ($M_1/M_\odot$) & $N$ & $d_0$ [pc] & $N_0$ & $\alpha$ & \multicolumn{2}{c}{$C_{\mathrm{exp}}(20\text{~pc})$} & \multicolumn{2}{c}{$C_{\mathrm{obs}}(20\text{~pc})$} & \multicolumn{2}{c}{$C_{\mathrm{obs}}(50\text{~pc})$} & \multicolumn{2}{c}{$C_{\mathrm{obs}}(100\text{~pc})$} \\
\hline
M dwarfs ($< 0.6$)          &  625 &  7 &  7 & $1.79 \pm 0.23$ & $28\%$ & $\phantom{0}7\%$ & $37\%$ & $13\%$           &   $9\%$ & $\phantom{0}3\%$ &  $3\%$ & $\phantom{0}1\%$ \\
FGK dwarfs ($0.6$--$1.6$) & 4029 & 10 & 10 & $2.58 \pm 0.21$ & $75\%$ & $11\%$           & $83\%$ & $24\%$           &  $58\%$ & $18\%$           & $26\%$ & $\phantom{0}8\%$ \\
OBA ($\ge 1.6$)           & 1390 & 25 & 12 & $2.33 \pm 0.30$ & \multicolumn{2}{c}{$100\%^a$} & \multicolumn{2}{c}{$100\%^a$} & $68\%$ & $18\%$ & $37\%$ & $11\%$ \\
\hline
Low-mass ($< 0.8$)          & 1591 &  7 &  9 & $2.02 \pm 0.20$ & $36\%$ & $\phantom{0}8\%$ & $42\%$ & $13\%$           &  $15\%$ & $\phantom{0}5\%$ &  $5\%$ & $\phantom{0}2\%$ \\
Solar-type ($0.8$--$1.5$)   & 2862 & 10 &  6 & $2.59 \pm 0.28$ & $75\%$ & $14\%$           & $75\%$ & $28\%$           &  $59\%$ & $24\%$           & $29\%$ & $12\%$ \\
\hline
All systems                 & 6080 &  7 & 12 & $2.22 \pm 0.16$ & $44\%$ & $\phantom{0}8\%$ & $47\%$ & $13\%$           &  $23\%$ & $\phantom{0}7\%$ & $10\%$ & $\phantom{0}3\%$ \\
\hline\hline
\multicolumn{13}{l}{\scriptsize $^a$ Normalized to $100\%$ by construction at the anchor distance $d_0 = 25$~pc.}
\end{tabular}
\label{tab:compl}
\end{table*}

External volume-limited benchmarks confirm both the fidelity of the MSC and the substantial incompleteness of the current nearby census. Within $20$~pc, the MSC contains 131 hierarchies of grades 3--5, closely matching the 128 hierarchies compiled in the dedicated 20~pc census of \citet{Kirkpatrick2024}. However, the $d^3$ extrapolation from $7$~pc predicts $280 \pm 81$ hierarchies within $20$~pc, indicating that both the MSC and \citet{Kirkpatrick2024} are still only $47 \pm 13\%$ complete (mainly missing low-mass and unresolved subsystems). Extending the same extrapolation to $100$~pc predicts $(3.5 \pm 1.0) \times 10^4$ hierarchies, compared with the crude estimate of 19\,000 in \citet{GKM} and the 3490 systems currently catalogued in the MSC ($10 \pm 3\%$ complete).

For solar-type stars, \citet{R10} conducted the benchmark multiplicity survey within $25$~pc, finding 54 triple or higher-order hierarchies ($12\%$) among 454 systems with primary masses in the range $0.8 \le M_1/M_\odot \le 1.25$. Repeating our analysis on this exact mass interval ($N = 2072$, anchored at $d_0 = 10$~pc with $N_0 = 6$) yields a power-law slope $\alpha = 2.5 \pm 0.3$, which predicts $58 \pm 15$ systems within $25$~pc, while the MSC already contains 66 such hierarchies ($15\%$ of 454), surpassing \citet{R10} despite remaining incomplete. The $d^3$ extrapolation from $10$~pc predicts $94 \pm 38$ hierarchies within $25$~pc, corresponding to an MSC completeness of $C_{\mathrm{exp}} = 62 \pm 16\%$ and an implied hierarchical fraction of $21 \pm 9\%$, compared with $12\%$ in \citet{R10} and $13 \pm 1\%$ in \citet{FG67b}. Although still subject to the $\pm 41\%$ Poisson uncertainty on the $N_0 = 6$ local anchor, this result suggests that the true fraction of hierarchical systems among solar-type stars may be substantially higher than the canonical $13\%$.

%---------------------------------------------------------
\subsection{Distribution of Periods}
\label{sec:plps}

\begin{figure}
\epsscale{1.1}
%\plotone{fig/PLPS2.eps}
\includegraphics[width=\linewidth]{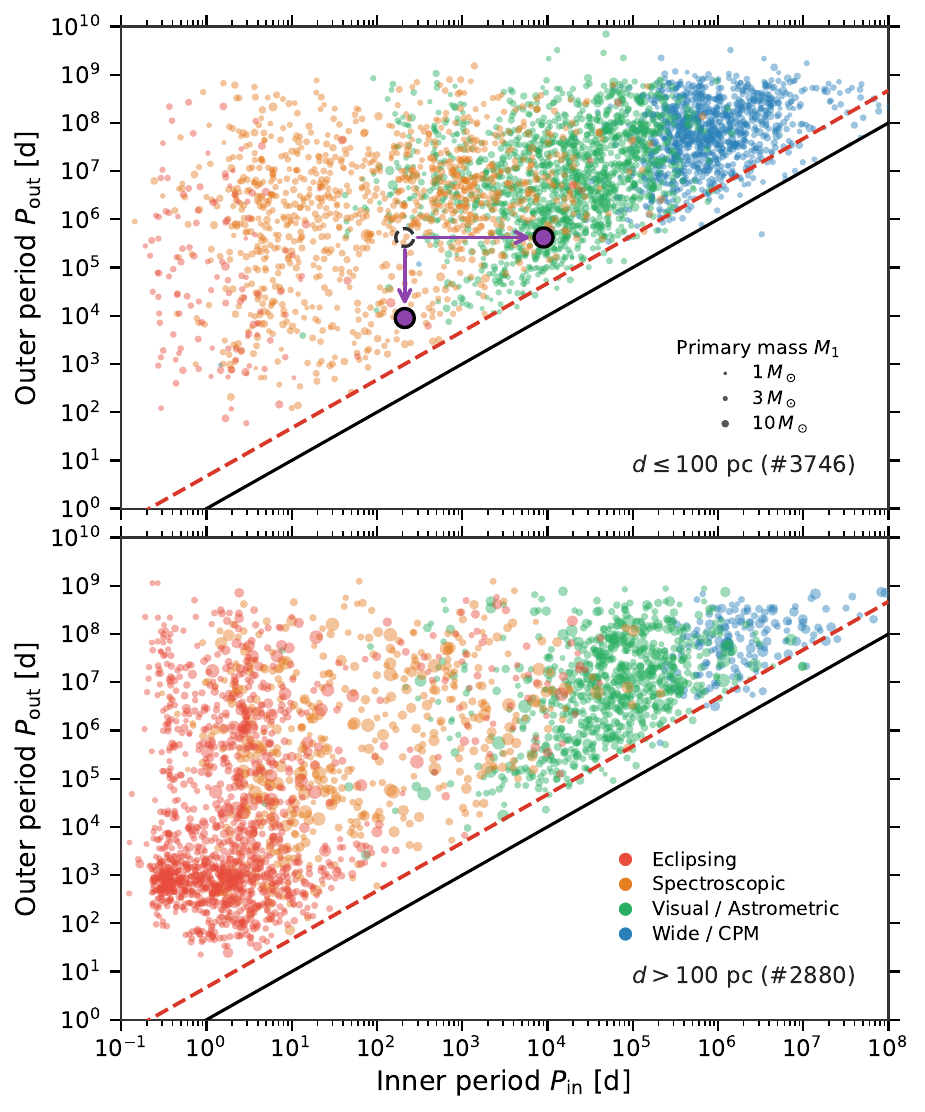}
%\plotone{plps-near.ps}
%\plotone{plps-far.ps}
\caption{Inner and outer periods for 3186 unique systems within 100\,pc
  (top) and for  2264 more distant ones (bottom) of grades 3--5 (3746 and 2880 adjacent subsystem pairs, respectively). Solid line marks period equality, dashed line is the dynamical stability limit. 
  Circles in the top plot show positions of HIP 59426 before and after discovery of its intermediate subsystem.
\label{fig:plps}
}
\end{figure}

The incompleteness of the MSC, linked to the discovery methods, makes a strong imprint on its statistics.  Periods of binaries and hierarchies span more than 10 orders of magnitude, and this vast range can be covered only by a combination of different methods. The immediate Solar Neighbourhood is explored relatively well ($75\%$ completeness for solar-type hierarchies within $20$~pc), hence the distributions of periods, mass ratios, etc. in the MSC can be representative (albeit biased) of the actual distributions. In contrast, distant hierarchies suffer from a huge observational selection.

Figure~\ref{fig:plps}  shows  the inner  and outer periods at adjacent hierarchy levels (in logarithmic scale) separately for hierarchies within and beyond 100\,pc.  They are colour-coded by detection techniques showing that each technique probes a given range of orbital periods. The size of the symbols is related to the primary mass at each hierarchical level. The dashed line depicts  the standard dynamical stability threshold $P_{\rm  out}/P_{\rm in} > 4.7$ \citep{Mardling2001}.  At long periods, some points are below  this line  due  to unknown orbits  (periods are estimated  crudely   from  projected  separations,  and   some   configurations appear as non-hierarchical). For systems beyond 100\,pc,  the concentration of points at outer period  of $\sim 10^3$ days is mainly produced  by  the Gaia  orbits  of  tertiary companions  to distant eclipsing binaries \citep{Czavalinga2023},  while  outer  periods of $\sim$100 days    mainly refer  to  compact triples found  in the Kepler  and TESS  data by eclipse timing or outer eclipses \citep{Borkovits2022}. The 100-pc plot shows that compact hierarchies with $P_{\rm out} < 10^3$ days, so prominent among distant systems, in fact are rare. 

Most nearby hierarchies are relatively wide, with both periods longer than $10^4$ days. The 100-pc plot reveals an intriguing bimodality at inner periods $10^2 < P_{\rm in} < 10^4$ days:  there is an emerging sequence of weakly hierarchical systems ($P_{\rm out}/P_{\rm in} \sim 10$) above the dashed line, and a population with long outer periods ($P_{\rm out} > 10^5$ days)  above it. The long-period group can become smaller when subsystems at intermediate levels are discovered in the future. For example, HIP~59426 (12114$-$1647) has been known as a triple with inner and outer periods of $212$ days and $\sim$1 kyr, respectively, until an intermediate subsystem with a period of $\sim$25~yr was discovered by \citet{Mendez2025}. In the $(P_{\rm in}, P_{\rm out})$ plot, the triple was located in the upper group at $\log P = (2.3, 5.6)$, but after the discovery, the 3+1 quadruple  gives two points at (2.3, 3.9) and (3.9, 5.6) located in the sequence of weak hierarchies (dashed open and purple-filled circles, respectively, in the upper panel of Figure~\ref{fig:plps}).   

If the reality of the group of weak hierarchies with $P_{\rm out}/P_{\rm in} \sim 10$ is strengthened by future discoveries, it would hint at a special formation mechanism. In weak hierarchies, the inner and outer subsystems interact dynamically, and inward migration (shrinking) of the outer pair should be accompanied by migration of the inner subsystem(s), otherwise the triple would break up. Interestingly, the weak-hierarchy sequence is discernible  in the bottom panel of Figure~\ref{fig:plps} among compact systems. Indeed, it is difficult to envision the origin of compact hierarchies without  some kind of joint migration.  

\begin{figure*}
\includegraphics[width=\linewidth]{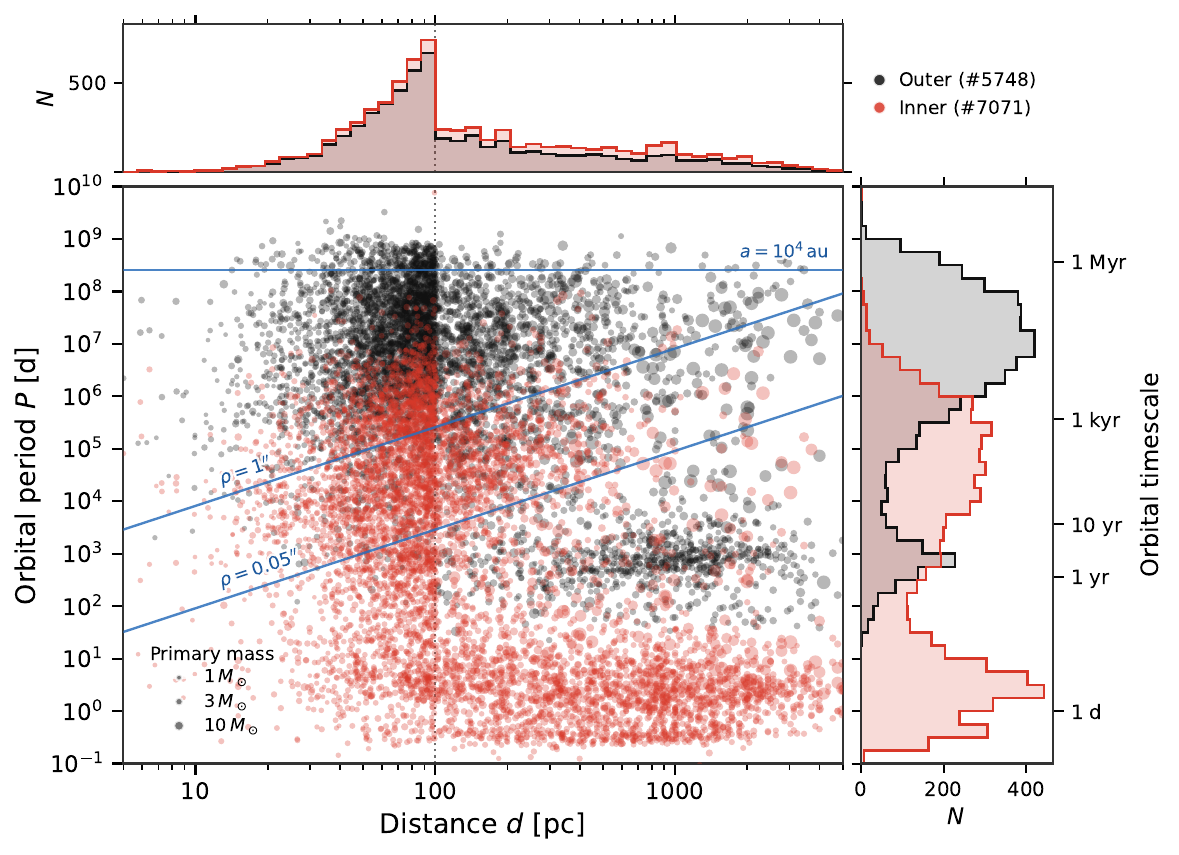}
\caption{Dependence of outer (black circles) and inner (red ones) periods on the distance (between 5~pc and 5~kpc) with symbol size scaling with primary mass. The solid blue lines show either constant angular separations or semi-major axis for total mass of 2~M$_\odot$. Top and right panels show the distance and period distributions.  
\label{fig:pdist} }
\end{figure*}

Figure~\ref{fig:pdist} further illustrates  the distance-dependent selection in the MSC.  The median subsystem total mass is about 1.7~M$_\odot$ for inner pairs and 2.3 ~M$_\odot$ for outer ones.
We show two constant angular separation lines choosing typical 2~M$_\odot$ for total mass subsystems\footnote{Changing the total mass by a factor of two  shifts the line vertically by no more than 0.15 dex.}: (i) one at $\rho=0.05$ arcsec, roughly corresponding to the diffraction limit of 4~m class speckle interferometry and adaptive optics; (ii) one at $\rho=1$~arcsec, corresponding to the lower limit of visual and common proper motions catalogues on one hand, and to the Gaia~DR3 resolved pairs. The horizontal line at $a=10^4$~au marks the approximate upper limit to the separation of bound stellar systems. Beyond that approximate limit, the mutual gravity of a wide pair is as strong as the Galactic tides or passing stars. The distance distribution (top panel) exposes the self-imposed 100 pc limit, strongly reflected in both inner and outer subsystems. 
The period distributions (right panel) are clearly bimodal for both outer and inner subsystems, reflecting the distinct observational regimes populating the catalogue. Wide visual and Gaia pairs produce the long-period modes at $\sim 29$~kyr for outer subsystems and $\sim 570$~yr for inner subsystems, whereas compact hierarchies discovered via eclipses dominate at $\sim 1$~kpc and beyond, generating the short-period modes at $\sim 2.2$~yr in outer subsystems and $\sim 2.8$~d in inner subsystems. Consequently, the apparent decline of long-period subsystems at large distances is an observational selection bias, due to angular resolution, contrast, and proper-motion limits.

\begin{figure*}[t]
  \centering
  \includegraphics[width=\textwidth]{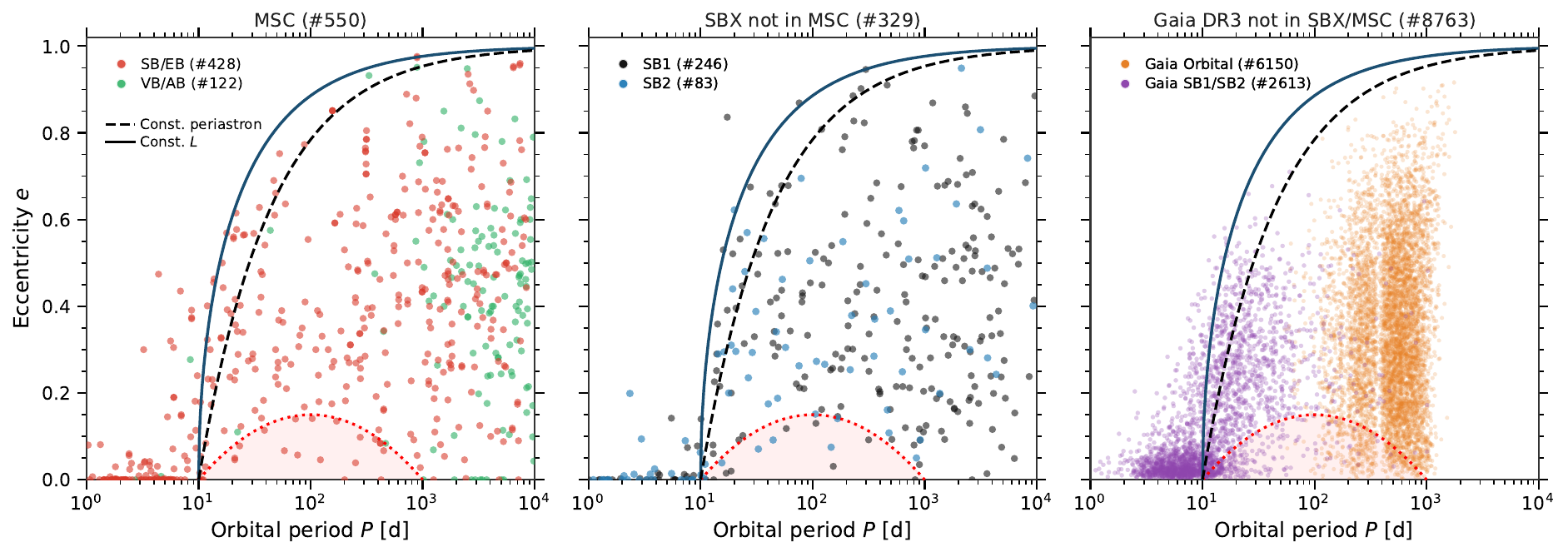}
  \caption{Period--eccentricity diagrams for three mutually exclusive samples of
    solar-type dwarfs ($4 < M_G < 9\,\mathrm{mag}$, $\varpi > 3\,\mathrm{mas}$):
    ground-based MSC hierarchies (left), SBX binaries not in MSC (middle), and
    quality-filtered Gaia DR3 NSS binaries not in SBX or MSC (right).
    The solid and dashed black curves trace constant angular momentum, and constant periastron distance, anchored at $P_0 = 10\,\mathrm{d}$. The dotted red parabola outlines the intermediate-period avoidance zone.}
  \label{fig:elogp}
\end{figure*}

Figure~\ref{fig:pdist} makes it visually clear that the full MSC is not a homogeneous sample: different discovery techniques (astrometry/imaging vs. eclipsing-binary timing) dominate at different distances and period regimes. This directly motivates restricting demographic or period-distribution analyses to volume-limited cuts (e.g.$<100$~pc). Notably, mass-scaled markers immediately highlight the Malmquist bias above 1~kpc and long periods ($\sim 10^4-10^8$~d), where the detected systems are predominantly massive O/B stars, in contrast to the lower-mass ETV/compact-triple bands at periods shorter than $10^4$~d.

\section{The period-eccentricity relation for solar-type dwarfs}
\label{sec:elogp}
Eccentricities of binary orbits reflect their formation and evolution. Orbits of close ($P < 10$~d) binaries are circularized by tides. Orbits of wide binaries  (separation $> 10^3$ au) are typically eccentric, and the thermal eccentricity distribution $f(e) = 2e$ is a good approximation. 
The scarcity of low-eccentricity orbits above the circularization period ($P_0 \sim 12$~d) was already highlighted by \citet{Duquennoy1991}, who found a bell-shaped eccentricity distribution peaking near $e \simeq 0.3$ for $P_0 \le P \le 10^3$~d and concluded that binaries formed with near-zero eccentricity are rare, while also noting that triple systems preferentially populate the highest eccentricities at $P > 10$~d. To assess the reality of the intermediate-period low-eccentricity avoidance zone (``void''), we construct three mutually exclusive samples sharing the same uniform selection cuts: parallax $\varpi > 3$~mas, Gaia absolute magnitude $4 < M_\mathrm{G} < 9$~mag (corresponding to [0.5, 1.2]~M$_\odot$ main-sequence dwarfs), and orbital period $1 \le P \le 10^4$~d: (i)~MSC ($N = 550$; 428 spectroscopic/eclipsing and 122 visual/astrometric orbits), comprising ground-based (non-Gaia) orbits in hierarchies of grades~3--5 (excluding trapezia, optical pairs, and binaries) with $M_G$ computed from the parent component's Gaia $G$ magnitude (or component~A when unavailable); (ii)~SBX not in MSC ($N = 329$; 246 SB1 and 83 SB2), taking the latest orbit per system from SBX \citep{SBX} with Gaia $G$ photometry (562 solar-type dwarfs) and excluding 233 MSC matches (via SBX notes, HIP/HD cross-identification, or within $15$~arcsec of an MSC component); and (iii)~Gaia DR3 not in SBX or MSC ($N = 8\,763$; 2\,613 \texttt{SB1}/\texttt{SB2} and 6\,150 \texttt{Orbital}), selected from two-body NSS orbits with $\sigma_e < 0.05$, $\sigma_P / P < 0.05$, and $\mathrm{goodness\_of\_fit} < 5$, further requiring $K_1/\sigma_{K_1} > 40$ and $\mathrm{flags} = 0$ for \texttt{SB1}/\texttt{SB2}, and $\mathrm{significance} > \max(20,\, 158/\sqrt{P})$ (with $P$ in~d; following table 1 of \citealt{Halbwachs2023}) for \texttt{Orbital}, after deduplicating by \texttt{source\_id} and removing 43 SBX and 82 MSC matches within $10$~arcsec.

Figure~\ref{fig:elogp} compares the resulting $e$--$\log P$ diagrams alongside two physical reference boundaries anchored at a circularization period $P_0 = 10$~d: the constant-angular-momentum circularization track (plain line, \citealt{Hut1981}),
\begin{equation}
  e = \sqrt{1 - \left(\frac{P_0}{P}\right)^{2/3}},
  \label{eq:const_L}
\end{equation}
and the constant-periastron envelope (dashed line, \citealt{Mazeh2008, Jorissen2009}),
\begin{equation}
  e = 1 - \left(\frac{P_0}{P}\right)^{2/3}.
  \label{eq:const_q}
\end{equation}
To test whether the apparent paucity of low-eccentricity orbits at intermediate periods (the ``void'') is a real feature or a selection effect, we also outline this empirical region with the parabola (dotted red line)
\begin{equation}
  e = 0.15\,\left[1 - (\log P - 2)^2\right],
  \label{eq:void}
\end{equation}
defined over $10 \le P \le 10^3$~d.

For non-circularized orbits ($P > 30$~d), MSC hierarchies exhibit systematically higher eccentricities ($\langle e \rangle = 0.43$) and a larger fraction of eccentric systems ($e > 0.05$) to the left of the constant-$L$ track (5\% vs.\ 3\%) than SBX binaries not in MSC ($\langle e \rangle = 0.40$), consistent with dynamical eccentricity excitation by outer companions. Both ground-based samples display the intermediate-period void 
%(3.8\% of MSC and 4.6\% of SBX-only orbits, {\bf [What are those percentages?]} with only 8 SBX-only systems in the core range $20 \le P \le 500$~d)
, whereas the clump of quasi-circular $\sim 3$~yr orbits ($600 \le P \le 1000$~d, $e < 0.15$) is concentrated in SBX systems not in MSC (9 vs.\ 4 in MSC). In the quality-filtered Gaia DR3 sample, imposing $K_1/\sigma_{K_1} > 40$ removes most spurious short-period ($P < 10$~d) eccentric spectroscopic solutions and exposes a central depletion in the void around $30 \lesssim P \lesssim 200$~d; nevertheless, Gaia eccentricities remain biased toward lower values ($\langle e \rangle = 0.27$ for \texttt{SB1}/\texttt{SB2} and $0.34$ for \texttt{Orbital}) owing to the rigid scanning law (which also causes the  deficit near one year periods) and reduced sensitivity to high-eccentricity orbits.
%because the Gaia automatic algorithm of orbit calculation adopts a circular orbit when it fits the data before testing eccentric solutions. 
Biases in the Gaia orbits (both spectroscopic and astrometric) distort the eccentricity distribution. This circumstance, mentioned by \citet{Wu2025}, undermines their $f(e)$ modeling.

%Because the intermediate-period void persists across all three disjoint samples (including isolated SBX binaries not in MSC) while quasi-circular orbits reappear near $P \sim 3$~yr, it cannot be explained by observational selection or third-body perturbations alone. Instead, it points to an intrinsic signature of binary formation and early inward migration below $P \sim 10^3$~d (such as eccentricity pumping by a circumbinary disk), which is subsequently reinforced in hierarchical multiples by dynamical interactions with outer companions.

This intermediate-period depletion (and the reappearance of quasi-circular orbits near $P \sim 3$~yr) was previously noted  in larger spectroscopic samples \citep{Udry1998} and high-completeness cluster surveys \citep{Torres2026}. Using Gaia DR3, \citet{Wu2025} showed that main-sequence binaries inward of a few~au follow a nearly universal Rayleigh eccentricity distribution ($\sigma_e \sim 0.3$), which naturally vanishes as $e \to 0$, although Gaia's rigid scanning law introduces a deficit near $P \sim 1$~yr
and reduces sensitivity to high eccentricities ($e \gtrsim 0.6$; \citealt{Bashi2023, El-Badry2024}). Because the void persists across all three mutually exclusive samples in Fig.~\ref{fig:elogp}, including SBX binaries not in MSC, it cannot be attributed to observational selection or third-body perturbations alone. Instead, it points to an intrinsic imprint of binary formation and early inward migration below $P \sim 10^3$~d: hydrodynamical simulations show that resonant interactions with a circumbinary disk pump binary eccentricities toward an equilibrium attractor at $e_{\mathrm{eq}} \sim 0.40\text{--}0.45$ while depleting low-eccentricity orbits \citep{Zrake2021, DOrazio2021, Siwek2023, Valli2024}. In MSC hierarchies, secular dynamical interactions with outer companions then
reinforce this primordial signature, raising the mean eccentricity, depleting the $\sim 3$~yr quasi-circular clump, and pushing inner subsystems to the left of the constant-$L$ circularization track.

%---------------------------------------------------------
%\subsection{}
%\label{sec:}

%---------------------------------------------------------
\section{Summary and Look Forward}
\label{sec:summary}

Like other compilative catalogues, the MSC records the current census of stellar hierarchies and reveals both their statistical properties and the associated observational selection. This, in turn, guides targeted observational programs aimed at filling the remaining gaps and testing emerging trends, which we regard as the primary role of the MSC. With the launch of MSC Navigator, the catalogue now supports standardized TAP/ADQL queries, interactive visual exploration, and automated cross-linking to Gaia and ADS.

Our completeness analysis demonstrates that the multiplicity census remains substantially incomplete even in the immediate Solar Neighbourhood. Within $25$~pc, the benchmark solar-type survey of \citet{R10} identified 54 hierarchical systems ($12\%$ of 454 stars). The MSC already lists 66 such systems ($15\%$), while the $d^3$ extrapolation from $10$~pc predicts $94 \pm 38$ hierarchies. The $\sim 28$ undiscovered hierarchies within $25$~pc likely hide in poorly explored corners of parameter space, such as subsystems in secondary components or distant low-mass companions to known binaries ($\alpha$~Cen and Proxima being the archetype). If our extrapolation holds, roughly {\em half} of non-single solar-type stars within $25$~pc are triple or higher-order hierarchies, revising the canonical $13\%$ hierarchical fraction upward to $(21 \pm 9)\%$. Moreover, completeness falls steeply with decreasing primary mass, from $(26 \pm 8)\%$ for FGK dwarfs down to $(3\pm1)\%$ for M dwarfs at $100$~pc, and the declining high-order fraction $f_{\ge 4}$ between $25$ and $100$~pc shows that many catalogued hierarchies are still only partially resolved, with missing inner or intermediate subsystems downgrading true quadruples into apparent triples.

Despite this incompleteness, the MSC opens an informative statistical window on hierarchical populations. On the sky (Figure~\ref{fig:sky}), confirmed hierarchies are remarkably balanced between hemispheres outside the Kepler footprint, while overdensities in Upper Scorpius and Taurus--Auriga confirm a higher multiplicity incidence among young stars. In the period--period plane (Figure~\ref{fig:plps}), an emerging sequence of weak hierarchies just above the dynamical stability threshold ($P_{\mathrm{out}}/P_{\mathrm{in}} \sim 10$) points toward joint inward migration of inner and outer subsystems; resolved low-mass weak hierarchies in the MSC further show progressively stronger mutual orbit alignment with decreasing separation ratio and primary mass and increasing inner mass ratio \citep{Tok2026}. Finally, comparing the $e$--$\log P$ diagrams of mutually exclusive MSC, SBX, and quality-filtered Gaia DR3 solar-type samples (Figure~\ref{fig:elogp}) demonstrates that the intermediate-period ($10 \le P \le 10^3$~d) low-eccentricity void is an intrinsic imprint of binary formation and early circumbinary-disk eccentricity pumping, which outer companions in MSC hierarchies further reinforce by exciting inner eccentricities and depleting the $\sim 10-1000$~d quasi-circular population.

The Gaia Data Release~4, just published with a 66-month baseline, 
opens major new avenues for enriching the MSC, although a systematic integration and/or comparison lie beyond the scope of this work.
Compared with DR3, the DR4 Non-Single Star (NSS) catalogue expands by more than one order of magnitude and introduces dedicated pipelines directly relevant for hierarchical multiplicity: (i) joint astrometric processing of resolved pair up to 4~arcsec flags more than 900\,000 candidates hierarchical triples \citep{Dsilva2026}; (ii) the RVS spectroscopic pipeline explicitely models spectroscopic triples (about a thousand of SB1-SB1, \citealt{Damerdji2026}); (iii) and the longer baseline extends astrometric, combined, and eclipsing binary orbits  \citep{Arenou2026} towards longer periods and fainter stars, where the largest completeness gain will be for nearby M dwarfs. Nevertheless, Gaia's scanning law, finite time span, and binary-only processing pipeline (which also biases its eccentricity distributions) limit its reach for hierarchical multiples unless paired with dedicated ground-based follow-up. This is especially true for compact and complex hierarchies, whose characterization requires a case-by-case approach and specialized tools.

So far, the MSC has been maintained by the part-time effort of one person (A.T.). Its 6080 hierarchies (grades 3--5) outnumber the spectroscopic binaries in SBX (4080), yet remain modest compared with the $\sim 10^5$ pairs in WDS and $\sim 10^6$ wide Gaia DR3 binaries \citep{ElBadry2021}. As astronomy moves deeper into the big-data era, progress in hierarchical multiplicity will rely on combining systematic mining of all-sky surveys \citep[e.g.,][]{Bashi2024}, targeted high-resolution and spectroscopic follow-up programs \citep{GKM}, and detailed individual studies, enabled by modern database infrastructure such as MSC Navigator and potentially involving citizen scientists.

%\acknowledgements
\begin{acknowledgments}

The research  was funded  by the  NSF's NOIRLab.   
T.M.\ is granted by the BELSPO Belgian federal research program FED-tWIN under the research profile Prf-2020-033\_BISTRO. 
This work  used the
SIMBAD   service  operated   by   Centre   des  Donn\'ees   Stellaires
(Strasbourg, France),  bibliographic references from  the Astrophysics
Data System  maintained by  SAO/NASA, and  the Washington  Double Star
Catalog maintained at  USNO.  This work has made use  of data from the
European       Space       Agency       (ESA)       mission       Gaia
(\url{https://www.cosmos.esa.int/gaia}),  processed by  the Gaia  Data
Processing        and         Analysis        Consortium        (DPAC,
\url{https://www.cosmos.esa.int/web/gaia/dpac/consortium}).    Funding
for the DPAC has been provided by national institutions, in particular
the  institutions participating  in the  Gaia Multilateral  Agreement.
Large Language Model tools were used to assist with language
editing and with drafting Python scripts for data analysis and
visualization. All AI-assisted code, calculations, figures, and cited
references were independently reviewed, executed on the local databases,
and validated against intermediate outputs by the authors.

\end{acknowledgments} 

\bibliography{triples.bib}
\bibliographystyle{aasjournal}

\end{document}